\documentclass[conference]{IEEEtran}
\IEEEoverridecommandlockouts

\usepackage{cite}
\usepackage{amsmath,amssymb,amsfonts}
\usepackage{algorithmic}
\usepackage{graphicx}
\usepackage{textcomp}
\usepackage{xcolor}
\usepackage{balance}
\usepackage{microtype}
\usepackage{hyperref}
\usepackage{eso-pic} 
\def\BibTeX{{\rm B\kern-.05em{\sc i\kern-.025em b}\kern-.08em
    T\kern-.1667em\lower.7ex\hbox{E}\kern-.125emX}}
\begin{document}

\AddToShipoutPictureBG*{%
  \AtPageUpperLeft{%
    \raisebox{-0.45in}{%
      \makebox[\paperwidth][c]{%
        \normalfont\small Accepted in the 2026 IEEE World Forum on Public Safety Technology (WF-PST)%
      }%
    }%
  }%
}

\title{
TwinGuard: Digital Twin based Threat Simulation in Hospital Employee Pre-Onboarding for Public Safety
~\vspace{-40pt}
}

\author{
\IEEEauthorblockN{\textsuperscript{} Sharif Noor Zisad}
\IEEEauthorblockA{\textit{Department of Computer Science} \\
\textit{University of Alabama at Birmingham}\\
Birmingham, Alabama, USA \\
szisad@uab.edu\vspace{-40pt}}
\and
\IEEEauthorblockN{\textsuperscript{}Ragib Hasan}
\IEEEauthorblockA{Department of Computer Science \\
University of Alabama at Birmingham\\
Birmingham, Alabama, USA \\
ragib@uab.edu\vspace{-40pt}}
}

\maketitle

\begin{abstract}
\label{sec:abstract}
As hospitals become more digital, systems such as electronic health records, radiology platforms, laboratory services, medication systems, and networked medical devices are becoming increasingly interconnected and complex. This growing complexity increases the risk of cyber threats that can disrupt hospital operations and affect patient safety. To address this challenge, we introduce TwinGuard, a digital twin framework designed to evaluate the cyber and public safety risks of newly hired hospital employees before their accounts are activated on the live network. Rather than relying only on manual review or fixed role templates, TwinGuard allows hospital administrators and security teams to simulate the possible impact of granting specific access privileges. Considering factors such as job role, requested systems, missing security controls, and background check uncertainty, the framework analyzes how an account could reach critical hospital systems, including EHR, PACS, pharmacy, and device management services. TwinGuard combines user centric digital twins, graph based attack path analysis, weighted risk scoring, and rule based decision logic to determine whether access requests should be approved, restricted, reviewed, or rejected. The system helps identify excessive permissions, detect risky attack paths, and recommend controls before access is granted. 
\end{abstract}

\begin{IEEEkeywords}
Digital Twin; Healthcare Security; IoMT; Access Control; Threat Simulation; Attack Path Analysis; Public Safety
\end{IEEEkeywords}

\vspace{-10pt}
\section{Introduction}
\label{sec:introduction}
\vspace{-2pt}
Hospitals are among the most important public safety institutions in modern society. They protect lives during emergencies, provide continuity of care for vulnerable populations, and support essential services such as diagnostics, imaging, medication delivery, emergency response, and critical communication across health networks~\cite{neprash2022trends,dameff2023adjacent,vanboven2024hacking}. As healthcare systems become increasingly digitized, the technologies that support these services including electronic health records (EHRs), radiology systems, laboratory platforms, identity and access management tools, connected medical devices, and cloud-based services are becoming more complex and more interconnected~\cite{edo2024zero,qureshi2026survey,ringeval2025digital}. This transformation brings important benefits in efficiency, information sharing, and care coordination, but it also creates new cybersecurity risks that can affect not only computer systems, but also real people’s safety. A single compromised account, over-permissioned identity, or weakly protected access path can create disruption in medication workflows, delay diagnostics, interfere with emergency treatment, or expose systems that directly affect patient care~\cite{neprash2022trends,neprash2026hacked,vanboven2024hacking}.

To improve public safety, hospitals must identify and reduce cyber risk before harm occurs. In cybersecurity, this is often approached through threat modeling, risk analysis, access control, and resilience planning~\cite{achuthan2025bridging,edo2024zero,ahmed2022hospital}. In healthcare, many existing approaches focus on runtime defense, such as zero-trust architectures, access governance, anomaly detection, SIEM monitoring, and post-deployment compliance assessment~\cite{edo2024zero,vukotich2023healthcare,ahmed2022hospital}. These are all important, but they share a common limitation in that they begin after a user account or access relationship already exists. They are designed to monitor, verify, or constrain access during operation, but they do not fully address the earlier and equally important issue of whether a new employee should receive a particular access profile in the first place. As a result, a hospital may activate a risky identity before any attack becomes visible, simply because the provisioning process depends on static role templates, informal approval practices, or incomplete onboarding information.

This problem is especially important during employee onboarding. Every newly hired clinician, technician, researcher, or administrative staff receives an identity that may reach multiple systems across the hospital. If that account is over-permissioned, insufficiently protected by controls such as MFA or training, or granted access while screening and uncertainty remain unresolved, it may create a latent attack path into safety-critical systems before the employee ever signs in~\cite{edo2024zero,vallee2025digital}. Unlike traditional runtime security tools, a pre-onboarding risk simulation framework can evaluate whether granting an account would create unacceptable cyber and public-safety exposure before the account becomes active on live network.

To address this gap, we present TwinGuard, a digital twin framework designed to help hospitals evaluate the cyber and public-safety risk of a newly hired employee before activation. TwinGuard uses a user-centric digital twin to simulate the behavior and reachable access paths of a new employee account under uncertain future conditions. Instead of assuming that a favorable background check or an approved role template is sufficient evidence of safety, the framework analyzes the systems requested by the employee and compares them against least privilege role baselines. It then enumerates graph based attack paths to high value hospital targets and computes a weighted risk score based on over permissioning, attack path reachability, safety exposure, and uncertainty. Later it applies explicit threshold logic and public-safety-oriented override rules to decide whether the onboarding request should be approved, approved with restrictions, held for review, or rejected. In this case, TwinGuard acts not only as a scoring engine, but also as a proactive decision-support partner that helps hospital stakeholders understand where risk is emerging, why a request is dangerous, and what restrictions or controls may reduce harm before access is granted.

\noindent\textbf{Contribution:}
The contributions of this paper are as follows:
\begin{enumerate}
    \item We propose TwinGuard, a user-centric digital twin framework that evaluates the cyber and public-safety risk of a newly hired hospital employee before activation.
    \item We develop a pre-onboarding risk methodology that combines role-baseline deviation analysis, graph-based attack-path enumeration, weighted risk scoring, and rule-based public-safety overrides.
    \item We provide a quantitative evaluation of the prototype using a balanced synthetic onboarding dataset and show that the framework achieves perfect unsafe-case detection with zero false negatives.
\end{enumerate}

\noindent\textbf{Organization:}
The remainder of this paper is organized as follows. Section~\ref{sec:background} presents the background on healthcare digital twins, hospital cybersecurity, and public-safety-oriented access control. Section~\ref{sec:literature_review} reviews related work from the last ten years. Section~\ref{sec:methodology} describes the TwinGuard methodology, including graph-based risk modeling, scoring, and decision logic. Section~\ref{sec:experiment} reports the quantitative evaluation results and discusses the implications for hospital public safety. Finally, Section~\ref{sec:conclusion} concludes the paper and outlines future directions.
\vspace{-15pt}
\section{Background}
\label{sec:background}

\vspace{-3pt}
\subsection{Digital Twins in Healthcare}
A digital twin is a virtual representation of a real-world system that is continuously updated with information about that system and can be used to simulate, monitor, analyze, and predict behavior before changes are applied in the physical environment~\cite{ringeval2025digital,pellegrino2025conceptual,meijer2023methodological}. In healthcare, digital twins are increasingly used to support precision medicine, patient monitoring, hospital operations, treatment planning, and workflow optimization~\cite{ringeval2025digital,tudor2025human,kuruppu2025critical,vallee2025digital}. Instead of treating a hospital or a patient as a static object, a digital twin provides a dynamic model that can respond to new inputs and help decision makers reason about future conditions. This is especially useful in environments where safety, timing, and uncertainty matter, such as hospitals, emergency systems, and critical care workflows~\cite{pellegrino2025conceptual,kuruppu2025critical}.

Digital twins are important in healthcare as modern health systems are highly interconnected and difficult to manage manually. A single hospital may depend on EHR platforms, radiology systems, laboratory systems, pharmacy services, cloud infrastructure, mobile devices, identity systems, and connected medical equipment, all operating at the same time~\cite{kruse2017cybersecurity,vallee2025digital}. Since these systems interact with one another, a problem in one part of the environment can quickly affect other parts. A digital twin helps by creating a virtual space where those interactions can be examined safely. Rather than waiting for a real failure to occur, hospital staff can use a twin to test what might happen under different scenarios, identify weak points, and make safer decisions before deploying changes~\cite{ringeval2025digital}.

\vspace{-3pt}
\subsection{Hospital Cybersecurity and Public Safety}
Hospitals are not ordinary IT environments. They are safety-critical organizations where cyber failures can affect emergency continuity, treatment timing, diagnostics, medication delivery, and patient outcomes~\cite{neprash2022trends,neprash2026hacked,dameff2023adjacent,vanboven2024hacking}. Modern hospitals depend on digital systems to coordinate many essential functions, including admissions, charting, imaging, laboratory results, medication orders, communication, billing, and medical device management~\cite{qureshi2026survey}. Because these services are highly interconnected, cybersecurity incidents in hospitals can spread far beyond data loss or privacy violation. A compromised system may delay procedures, interrupt workflow, divert ambulances, or reduce care capacity during critical periods~\cite{neprash2026hacked,dameff2023adjacent,vanboven2024hacking}.

The public-safety relevance of hospital cybersecurity has become clearer in recent years. Studies have shown that ransomware attacks against healthcare delivery organizations increased sharply over time and became more disruptive to care~\cite{neprash2022trends}. Later work found that such attacks were associated with measurable decreases in hospital volume and increases in in-hospital mortality among patients who were already admitted when attacks began~\cite{neprash2026hacked}. Additional studies found that attacks on one hospital system can cause spillover disruption in adjacent emergency departments and place burdens on surrounding hospitals~\cite{dameff2023adjacent}. These findings show that hospital cyber resilience is directly connected to public safety, not only to compliance or information assurance.

~\vspace{-18pt}
\subsection{Access Control, Zero Trust, and the Pre-Onboarding Gap}
Access control is the process of deciding which users may access which systems under which conditions. In healthcare, this has traditionally relied on role-based access control, organizational policy, supervisor approval, and technical authentication controls~\cite{ferdowsi2020access,ahmed2022hospital}. More recent work has shifted toward zero trust, which assumes that no user, device, or session should be trusted automatically and that access should be continuously verified~\cite{edo2024zero,vukotich2023healthcare}. This is a major improvement over older perimeter-based security models because hospitals now operate with distributed infrastructure, mobile workforces, cloud systems, and increasing insider-threat complexity.

However, zero trust is still mainly a runtime philosophy. It helps determine whether access should continue, whether a session should be re-verified, and whether context changes should alter authorization~\cite{edo2024zero,vukotich2023healthcare}. It does not fully address the earlier issue of whether a newly hired employee should receive a particular access profile at all. If an account is created with unsafe or overly broad permissions, runtime monitoring may detect misuse at a later stage, but the risky access relationship has already been established.
~\vspace{-5pt}

\section{Literature Review}
\label{sec:literature_review}

\begin{figure*}[!ht]
    \centering
    \includegraphics[width=1.9\columnwidth]{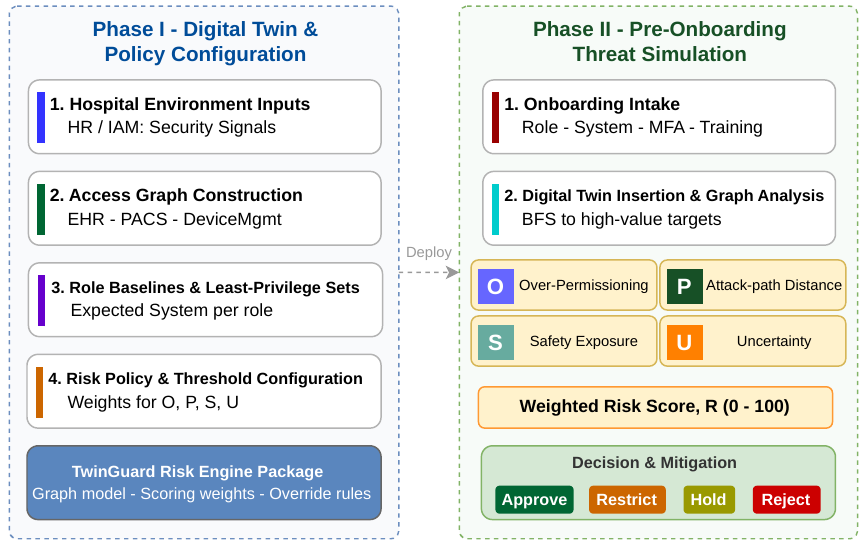}
    ~\vspace{-10pt}
    \caption{System architecture of TwinGuard}
    \label{fig_methodology_workflow}
    ~\vspace{-25pt}
\end{figure*}

In this section, we review recent work related to digital twins in healthcare, cybersecurity-oriented digital twins, hospital cybersecurity and public safety, zero-trust access control, and AI-driven security orchestration.

Meijer et al.\ discussed methodological challenges and opportunities in healthcare digital twins, particularly the difficulty of modeling uncertainty, integrating heterogeneous data sources, and ensuring predictive validity~\cite{meijer2023methodological}. Similarly, Tudor et al.\ conducted a scoping review of human digital twins in healthcare and found that only a small fraction of published systems satisfied strong criteria for dynamic updating, personalization, and validation~\cite{tudor2025human}. These studies underscore the importance of uncertainty-aware and well-scoped digital twins. However, both works focus primarily on patient or clinical twins rather than cybersecurity or onboarding risk.

Pellegrino et al.\ proposed a conceptual framework for evaluating healthcare digital twins through a systematic meta-review~\cite{pellegrino2025conceptual}. They emphasized that digital twins must be assessed across functional, technological, and operational dimensions rather than solely by technical design. This framework is valuable for understanding healthcare twin maturity, but it does not address cyber-risk simulation, access provisioning, or public-safety implications.

On the cybersecurity side, Achuthan et al.\ conducted a thematic analysis of cybersecurity and digital twin research, showing that security twins are increasingly used for proactive threat analysis, anomaly detection, and risk prediction~\cite{achuthan2025bridging}. They identified key challenges related to scalability, synchronization fidelity, and governance. Baiardi and Sammartino proposed a simulation-powered security twin that uses graph-based representations and probabilistic analysis to assess intrusion risk in complex infrastructures~\cite{baiardi2026simulation}. These studies support the feasibility of graph-based cyber-risk simulation, but they are not hospital-specific and do not focus on employee onboarding or public-safety decision making.


Hospital-specific cybersecurity studies further highlight the public-safety implications of cyber incidents. Ahmed et al.\ proposed a cybersecurity evaluation model for hospitals that helps organizations assess their overall security posture~\cite{ahmed2022hospital}. Qureshi and Koo surveyed cybersecurity threats and privacy issues in healthcare systems, emphasizing ransomware, insider threats, and connected medical devices~\cite{qureshi2026survey}. These works clearly establish hospital cybersecurity as a critical public safety concern, but they focus on organization-level assessment rather than pre-onboarding identity simulation.

Recent work on zero trust has improved healthcare access control practices. Edo et al.\ proposed a zero-trust architecture for health information systems that supports continuous verification and context-aware authorization~\cite{edo2024zero}. Vukotich similarly argued for adopting zero trust in healthcare to reduce implicit trust in users and systems~\cite{vukotich2023healthcare}. While these approaches align with the least-privilege philosophy, zero trust primarily addresses runtime access decisions and does not evaluate whether a requested access profile should be created or not.

Based on the literature reviewed above, we  can see that previous research addresses healthcare digital twins, cybersecurity digital twins, hospital security assessment, and zero-trust access control as largely separate problems. To the best of our knowledge, no existing work has proposed a public-safety-oriented, user-centric digital twin that evaluates the cyber risk of a new hospital employee before account activation. We address this gap by develoing a pre-onboarding hospital threat simulation framework that combines digital twin modeling, graph-based reachability analysis, and risk assessment.
\section{Methodology}
\label{sec:methodology}

The methodology of TwinGuard is organized into two sequential phases, as illustrated in Figure~\ref{fig_methodology_workflow}. 


\subsection{Phase I: Digital Twin and Policy Configuration}
Phase I establishes the static configuration required for pre-onboarding simulation. This phase is performed at the organizational level and does not depend on individual onboarding requests. It begins with hospital environment inputs drawn from HR systems, identity and access management (IAM) policies, and security governance rules. Based on these inputs, TwinGuard defines role-based least-privilege baselines that specify the minimum set of systems for each employee role.

Using these baselines, TwinGuard constructs a reduced but operationally meaningful access graph representing the hospital environment. The graph includes clinically and operationally critical systems such as EHR, PACS, pharmacy, laboratory systems, research storage, device management, and administrative portals. Directed edges represent reachable relationships between systems. Each node is annotated with criticality and safety relevance to reflect its potential impact on patient care and hospital operations.

Phase I also configures the risk policy, including scoring weights and decision thresholds. These parameters remain fixed across onboarding requests and ensure consistent interpretation of cyber and public-safety risk throughout the organization.

\subsection{Phase II: Pre-Onboarding Threat Simulation}
Phase II is executed for each onboarding request. It begins with onboarding intake, where TwinGuard collects structured information about the candidate employee, including role, requested systems, supervisor approval status, multi-factor authentication (MFA) state, training completion, background-check status, probation window, and business justification. These inputs are treated as bounded trust signals rather than indicators of benign or malicious intent.

The candidate account is then virtually inserted into the digital twin by treating the requested systems as entry points into the access graph. TwinGuard performs bounded graph traversal to enumerate reachable paths from these entry points to high-value hospital targets. This simulation estimates the potential threat radius that could emerge if the account were misused, compromised, or over-permissioned after activation.

\vspace{-5pt}
\subsection{Risk Factor Calculation (R)}
TwinGuard computes four interpretable risk components that jointly capture cyber and public-safety exposure. Over-permissioning (O) measures deviation from role-based least privilege by identifying non-baseline requested systems and missing security controls such as supervisor approval, MFA, or training. Attack-path distance (P) reflects how easily the requested access can reach high-value hospital systems through shortest graph paths. Safety exposure (S) captures the clinical and operational importance of reachable targets, giving higher weight to systems that directly affect patient care, such as EHR, pharmacy, PACS, and device management. Uncertainty (U) represents unresolved onboarding risk factors, including incomplete screening, short probation windows, or missing controls, acknowledging that hiring-stage evidence provides only limited assurance. These components are combined to calculate the final risk score which is shown in Equation~\ref{eq:risk_score}.
\begin{equation}
R = 0.30\,O + 0.30\,P + 0.20\,S + 0.20\,U
\label{eq:risk_score}
\end{equation}

\vspace{-8pt}
\subsection{Decision and Mitigation}
The final risk score (R) is mapped to one of four operational decisions including Approve ($R < 25$), Approve with Restrictions ($25 \leq R < 45$), Hold for Review ($45 \leq R < 65$), or Reject ($R \geq 65$). Score-based thresholds provide an initial classification, which is augmented by rule-based overrides designed to prioritize public safety.

For non-approved cases, TwinGuard generates mitigation recommendations such as removing non-baseline systems, enforcing MFA, completing mandatory training, applying staged or time-bounded access, or reducing network reachability. In this way, TwinGuard functions not only as a screening mechanism but also as a prescriptive decision-support tool that helps hospitals reduce risk before access is granted.
\vspace{-2pt}
\section{Experiment and Results}
\label{sec:experiment}
\vspace{-2pt}
We evaluated TwinGuard to determine whether it can correctly classify hospital onboarding requests into the four operational decision classes (Approve, Approve with Restrictions, Hold for Review, Reject), and function effectively as a pre-onboarding screening layer that identifies unsafe access requests before activation. Since real hospital onboarding records are difficult to obtain, we conducted a scenario-based evaluation using a balanced synthetic dataset of 100 onboarding cases, with 25 cases per ground-truth class. The scenarios covered baseline requests, mild over-permissioning, unresolved uncertainty, and clearly unsafe cases involving systems such as DeviceMgmt. Each case included role, requested systems, screening status, MFA, training status, supervisor approval, and probation duration.

Performance was evaluated using four-class classification metrics and binary safety metrics, where Hold for Review and Reject were treated as unsafe outcomes. We also evaluated mitigation effects and the consistency of risk score behavior under controlled variations in onboarding conditions. Table~\ref{tab_quant_results} summarizes the results. The performance of TwinGuard was strongest for safety-critical classes. The Reject class achieved an F1 score of 0.9583, and the Hold for Review class achieved an F1 score of 0.7813. In contrast, the system was conservative for lower-risk cases, particularly in distinguishing Approve from Approve with Restrictions.

\vspace{-15pt}
\begin{table}[!ht]
    \centering
    \caption{Quantitative evaluation results}
    \label{tab_quant_results}
    \vspace{-8pt}
    \begin{tabular}{|l|c|}
        \hline
        \textbf{Metric} & \textbf{Value} \\
        \hline
        Total cases & 100 \\
        \hline
        Macro precision & 0.7587 \\
        \hline
        Macro recall & 0.66 \\
        \hline
        Macro F1 & 0.6303 \\
        \hline
        Unsafe detection rate & 1.0 \\
        \hline
        False negative rate & 0.0 \\
        \hline
        False positive rate & 0.24 \\
        \hline
        Average excess-permission reduction & 1.0 \\
        \hline
        Average critical-target exposure reduction & 0.0 \\
        \hline
        Average attack-path risk reduction & 0.0016 \\
        \hline
        Trend consistency rate & 1.0 \\
        \hline
    \end{tabular}
    \vspace{-8pt}
\end{table}

Most importantly, when evaluated as a binary public-safety screening system, TwinGuard achieved an unsafe detection rate of 1.0 with a false negative rate of 0.0. This means that the framework did not miss any unsafe onboarding requests in the evaluation dataset. This conservative behavior resulted in a false positive rate of 0.24, meaning that some low risk cases were flagged for escalation unnecessarily. From a public-safety perspective, this trade-off is acceptable because the cost of unsafe approval in a hospital environment is significantly higher than the cost of additional review.

\begin{figure}[!h]
    \centering
    \includegraphics[width=1\columnwidth]{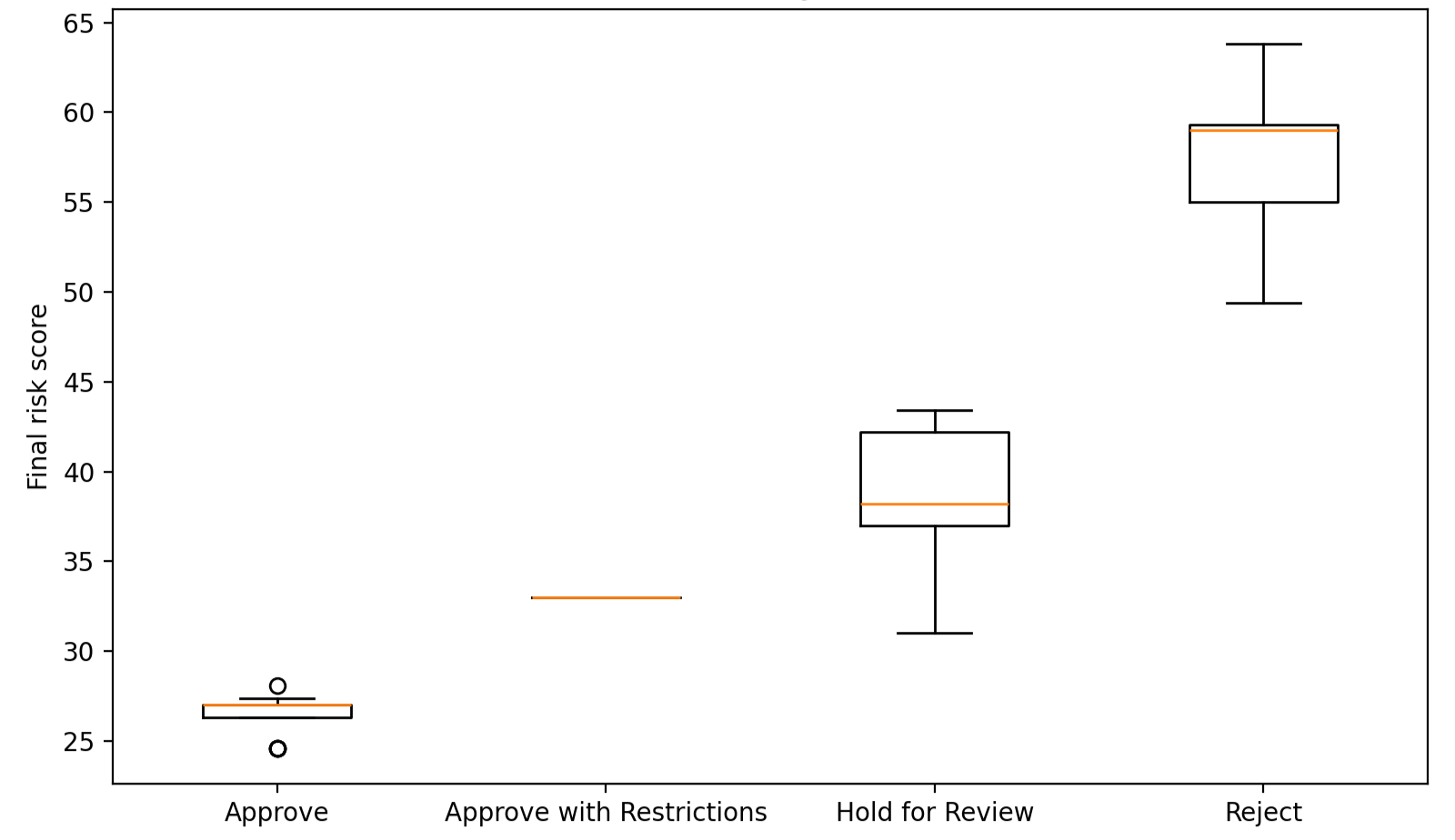}
    \vspace{-22pt}
    \caption{Distribution of final risk scores by ground-truth decision class.}
    \label{fig_risk_distribution}
    \vspace{-10pt}
\end{figure}

Figure~\ref{fig_risk_distribution} shows the distribution of final risk scores across the four ground-truth decision classes. The figure demonstrates clear separation between classes. Approve cases cluster tightly around low scores (approximately 25 to 28), indicating stable low-risk behavior. Approve with Restrictions cases occupy a narrow mid-range around the restriction threshold. Hold for Review cases show a broader distribution, reflecting higher variability driven by uncertainty and partial critical reach. Reject cases concentrate at the highest scores (approximately 55 to 65), corresponding to significant reachability to critical systems and multiple missing security controls.

\vspace{-15pt}

This distribution supports two important claims. First, the risk score behaves consistently and aligns with meaningful decision boundaries. Second, the overlap between Approve with Restrictions and Hold for Review explains the cautious escalation behavior, while the clear separation of Reject cases accounts for the system’s perfect detection of unsafe cases.

\begin{figure*}[!t]
    \centering
    \includegraphics[width=2\columnwidth]{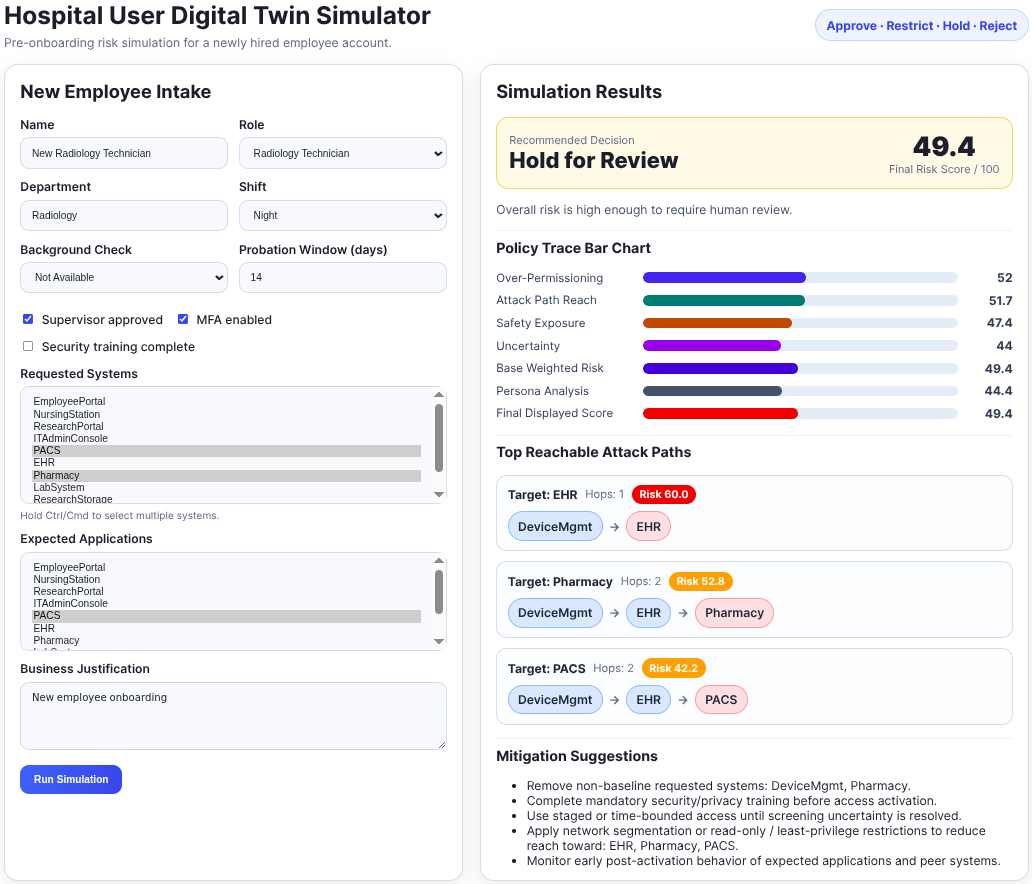}
    \vspace{-10pt}
    \caption{TwinGuard prototype interface showing pre-onboarding intake, risk score, policy trace, and attack-path summaries.}
    \label{fig_twinguard_ui}
    \vspace{-18pt}
\end{figure*}

Figure~\ref{fig_twinguard_ui} shows the TwinGuard simulation interface. The interface allows a reviewer to input onboarding attributes such as employee role, requested systems, background-check status, training completion, MFA state, and probation window. After simulation, the system presents the recommended decision, final risk score, component-level risk breakdown, policy trace, simplified attack-path summaries, and mitigation suggestions.

As a representative case study, we evaluated a new radiology technician requesting access to PACS, Pharmacy, and DeviceMgmt. While PACS aligns with the role baseline, the additional systems created non-baseline access to safety-critical targets. Combined with incomplete training, a short probation window, and unresolved background-check status, the request generated multiple short-hop attack paths to EHR, Pharmacy, and PACS. TwinGuard assigned a final risk score of approximately 49.4 and recommended Hold for Review, illustrating the framework’s safety-first behavior even when the employee role itself appears as safe.

Taken togethee, quantitative metrics, risk-score distribution, and the case study support the central claim of this paper, pre-onboarding cyber-risk simulation can serve as a practical and defensible public-safety control in hospital environments.
\vspace{-2pt}
\section{Conclusion}
\label{sec:conclusion}

In this study, we introduced TwinGuard, a digital twin framework designed to simulate the cyber and public-safety risk of a newly hired hospital employee before the employee’s account is activated on the live network. By combining role-baseline comparison, graph-based attack-path analysis, weighted risk scoring, uncertainty modeling, and rule-based decision logic, TwinGuard enables hospitals to evaluate whether a requested access profile should be approved at all and whether it creates unacceptable reachability to safety-critical systems such as EHR, PACS, pharmacy, or device-management platforms. This upstream capability is particularly important in healthcare, where cyber failures can disrupt clinical workflows, emergency continuity, and patient safety~\cite{neprash2022trends,neprash2026hacked,dameff2023adjacent,vanboven2024hacking}.

Experimental results demonstrate that TwinGuard is effective as a safety-first pre-onboarding screening framework. On a balanced 100-case synthetic onboarding dataset, the system achieved  an unsafe-case detection rate of 1.0 with a false negative rate of 0.0 when unsafe cases were defined as Hold for Review or Reject. This means that the framework did not miss any unsafe onboarding requests in the evaluation dataset, a critical property for public-safety-oriented hospital access screening. Trend analysis further showed that risk scores increased consistently under worsening conditions, such as added non-baseline systems, missing MFA, unresolved screening, and incomplete training.

Despite these strengths, the current prototype has limitations. The system remains conservative for low-risk cases, as reflected in reduced recall for the Approve class and overlap between Approve with Restrictions and Hold for Review. In addition, while excess permissions were successfully removed in simulated remediation, the current mitigation model does not yet produce substantial reductions in graph-based critical-target exposure because it does not fully transform the underlying trust graph or enforcement state. Finally, the evaluation relied on a synthetic dataset rather than expert-labeled or real hospital onboarding records, which limits claims of deployment readiness.

Future work will address these limitations by calibrating thresholds and override rules using expert-labeled onboarding cases, extending the digital twin with enforcement-aware graph updates and segmentation effects, and integrating TwinGuard more deeply with closed-loop security architectures such as LabOrchestrator~\cite{zisad2026laborchestrator}. In this architecture, the pre-onboarding digital twin can pass restrictions and rationale to explainable authorization mechanisms and receive behavioral feedback from post-deployment monitoring systems. Together, these enhancements will strengthen the robustness and operational applicability of TwinGuard and help establish pre-onboarding digital twins as a practical public-safety technology for improving hospital cyber resilience.
\balance
\bibliographystyle{IEEEtran}
\vspace{-5pt}
\bibliography{references}

\end{document}